\documentclass[twocolumn,aps,pra,longbibliography]{revtex4-2}
\usepackage{graphicx}
\usepackage{float}
\usepackage{color}
\usepackage{epstopdf}
\usepackage{amsmath}
\usepackage{braket}
\usepackage{amsthm}
\usepackage{amssymb}
\usepackage{amsfonts}
\usepackage{txfonts}
\usepackage{mathtools}
\usepackage{bm}
\usepackage{hyperref}
\usepackage{lipsum}
\usepackage{natbib}
\usepackage{physics}
\usepackage{cancel}
\usepackage{tikz}
\usepackage{comment}

\usepackage{letltxmacro}
\LetLtxMacro{\originaleqref}{\eqref}
\renewcommand{\eqref}{Eq.~\originaleqref}

\newtheorem{proposition}{Proposition}[section]
\newtheorem{Definition}{Definition}[section]
\newtheorem{Lemma}{Lemma}[section]
\newtheorem{Theorem}{Theorem}[section]

\newcommand{\IND}{\text{IND}}

\newcommand{\LGIonetwothree}{\mathrm{LGI_{123}}}

\newcommand{\Pred}{\mathrm{Pred}}

\newcommand{\NSIT}{\mathrm{NSIT}}
\newcommand{\MR}{\rm{MR}}
\newcommand{\NIM}{\rm{NIM}}

\begin{document}

\title{Three-Time Predictability and Quantum Random Number Generators}
\author{Francesco Carli}
\email{francesco.fc.fc@gmail.com}
\affiliation{Dipartimento di Fisica, Universit\`a di Genova, via Dodecaneso 33, I-16146, Genova, Italy}

\author{Dario Melegari}
\affiliation{Dipartimento di Fisica, Universit\`a di Genova, via Dodecaneso 33, I-16146, Genova, Italy}
\affiliation{INFN - Sezione di Genova, via Dodecaneso 33, I-16146, Genova, Italy}

\author{Paolo Solinas}
\affiliation{Dipartimento di Fisica, Universit\`a di Genova, via Dodecaneso 33, I-16146, Genova, Italy}
\affiliation{INFN - Sezione di Genova, via Dodecaneso 33, I-16146, Genova, Italy}

\begin{abstract}
We propose a scheme for generating and certifying randomness in a quantum system by extending predictability---the ability to predict measurement outcomes with certainty---to three-time sequential measurements.
Previous approaches based on two-time predictability link randomness certification to violations of Leggett--Garg inequalities, which provide sufficient but not necessary conditions for detecting quantum effects.
We introduce three-time predictability and relate it to a criterion that is necessary and sufficient for detecting quantum effects within the framework considered.
We derive a tight lower bound on the min-entropy of three binary outcomes as a function of the violation of a three-time no-signaling-in-time condition.
We illustrate the framework using a single qubit undergoing unitary evolution and sequential projective measurements.
For this model, the three-time scheme saturates the bound and attains the maximum possible min-entropy of $3$ bits per outcome sequence.
It also certifies quantum effects throughout the evolution parameter ranges.
By comparison, the two-time scheme reaches at most $\log_2(8/3)\simeq1.415$ bits, approximately $71\%$ of its maximum possible value of $2$ bits, and certifies randomness only over a restricted range of evolution parameters.
\end{abstract}

\maketitle


\section{Introduction}
\label{sec:introduction}

The ability to generate high-quality random numbers is essential to applications ranging from cryptography to large-scale Monte Carlo simulations in scientific computing and quantitative finance~\cite{barker2015random,glasserman2003montecarlo,metropolis1953equation,srivastava2014dropout}.
Many of these applications rely on pseudorandom number generators to produce long sequences efficiently.
However, these generators are deterministic: their output can be reproduced if the initial seed and the generation algorithm are known.

Quantum measurements offer a source of intrinsic randomness.
For example, when a two-level system is prepared in a superposition of the eigenstates of the measured observable, its measurement outcome cannot be predicted with certainty, even when the state is fully known.
This provides a physical basis for quantum random number generators (QRNGs).

For practical applications, it is desirable to enable end users to certify the randomness of the output without requiring detailed knowledge of the device's internal implementation.
Pironio \textit{et al.}~\cite{Pironio} proposed and experimentally demonstrated such a scheme, using violations of Bell inequalities~\cite{Bell_1964,CHSH_1969} to certify randomness generated by measurements on entangled quantum systems.
Subsequent work has further developed the theoretical framework and improved its experimental implementation~\cite{Brunner2014,Cavalcanti_Wiseman_2012,Bierhorst2018,Liu2021}.
Still, all these Bell-based certification schemes require preventing communication between the measurement devices.
Enforcing this requirement through spacelike separation imposes spatial and timing constraints that can limit the development of compact devices.

An alternative approach exploits temporal correlations obtained by measuring a single quantum system sequentially.
Such measurements can disturb the state and influence subsequent measurement outcomes.
This approach builds on the work of Leggett and Garg~\cite{LG_1985}, who derived inequalities constraining temporal correlations under the assumptions of macroscopic realism and noninvasive measurability.
These inequalities are temporal analogues of Bell inequalities.
Quantum systems can violate these bounds, revealing temporal correlations incompatible with the joint assumptions underlying their derivation.
A similar idea underlies an alternative scheme based on quantum non-demolition measurements (QNDM)~\cite{solinas2026arxiv, solinas2015fulldistribution,solinas2024,Solinas2026, gherardini2026arxiv}.

Building on this framework, Refs.~\cite{Mal_2016,Nath_2024} connected temporal correlations to predictability and randomness generation.
In particular, Mal \textit{et al.}~\cite{Mal_2016} showed that a violation of a Leggett--Garg inequality implies the failure of two-time predictability when the relevant no-signaling-in-time (NSIT) conditions hold \cite{Clemente_2015,Clemente_2016, Halliwell_2017}.
Nath \textit{et al.}~\cite{Nath_2024} subsequently proposed and experimentally demonstrated a protocol for certifying randomness.
The certification of the quantum origin of the randomness is done on the outcome random string and it does not require a complete characterization of the devices.
Under these assumptions, the observed measurement statistics provide a lower bound on the min-entropy of the generated outcomes.

In these schemes, randomness is certified when the LGI is violated. However, the violation of an LGI is only a sufficient condition for the presence of quantum effects~\cite{Clemente_2016}: depending on the initial state and the dynamical evolution, there are parameter regions in which there is a quantum evolution while the LGI is satisfied, and there the two-time protocol cannot certify randomness. Moreover, a pair of binary outcomes carries at most $2$ bits, and the maximal min-entropy certified by the two-time protocol is about $71\%$ of this maximum~\cite{Nath_2024}.

In this work, we extend the operational analysis of predictability to three-time measurement sequences. We define three-time predictability and establish its relation to the NSIT conditions~\cite{Clemente_2015,Clemente_2016,Halliwell_2017}. In particular, under the assumptions of our framework, a violation of the relevant NSIT condition implies a failure of three-time predictability.

We demonstrate the advantages of this extension using a single-qubit model.
Compared with the two-time scheme, the three-time scheme achieves a higher min-entropy per outcome sequence and certifies the quantum origin of randomness over a broader range of evolution parameters.
For suitable parameter values, it reaches the maximum possible min-entropy of $3$ bits per sequence of three binary outcomes.
Certification is possible throughout the parameter range, except at isolated points where the relevant NSIT violation vanishes.

In Sec.~\ref{sec:macrorealistic_frameworks}, we introduce the operational framework and the conditions of intermediate and strong macrorealism. In Sec.~\ref{sec:predictability}, we define predictability for two- and three-time sequences and study its relation to macrorealism under specified NSIT conditions. In Sec.~\ref{sec:three_time_min_entropy}, we define the corresponding three-time min-entropy, and in Sec.~\ref{sec:certified_bound} we derive a lower bound on it as a function of the violation of $\NSIT_{1(2)3}$. Subsequently, in Sec.~\ref{sec:results}, we present our results for a single-qubit model and compare the macrorealistic conditions and the two- and three-time min-entropies. Finally, Sec.~\ref{sec:conclusion} contains our conclusions.

\section{Measurement Framework and Macrorealism}
\label{sec:macrorealistic_frameworks}

\subsection{Measurement protocols and induction}
\label{sec:useful_concepts}

We adopt the operational description of sequential measurements introduced by Mal \textit{et al.}~\cite{Mal_2016} and consider sequential measurements on a single system at times $0<t_1<t_2<t_3$. 
At each time $t_i$, the measurement setting $Q_i$ specifies which observable is measured.
The measurement produces an outcome denoted by $S_i\in\{-1,+1\}$; hence, each measurement has two possible outcomes.
The outcomes at $t_1$, $t_2$, and $t_3$ are denoted by $S_1$, $S_2$, and $S_3$, respectively.

For a fixed preparation procedure, $P(S_1S_2|Q_1Q_2)$ denotes the joint probability of obtaining outcomes $S_1$ and $S_2$ when measurements with settings $Q_1$ and $Q_2$ are performed at $t_1$ and $t_2$, respectively. 
Similarly, $P(S_1S_2S_3|Q_1Q_2Q_3)$ denotes the joint probability of the three outcomes in the three-measurement protocol. 
Since these are associated with measurement processes, each joint distribution is nonnegative and normalized over its outcomes.

Starting from the three-measurement probability $P(S_1S_2S_3|Q_1Q_2Q_3)$, we can calculate the marginal probabilities by summing over outcomes that are not retained, while keeping the measurement protocol fixed:
\begin{equation}
 P(S_1S_3|Q_1Q_2Q_3)
 :=\sum_{S_2 }P(S_1S_2S_3|Q_1Q_2Q_3),
\label{eq:three_time_marginal}
\end{equation}
where the sum runs over $S_2 \in\{-1,+1\}$.
Equation~\originaleqref{eq:three_time_marginal} is a marginalization identity within the three-measurement protocol. 

Despite the fact that $P(S_1S_3|Q_1Q_2Q_3)$ describes the probability of the sequential outcomes $S_1$ and $S_3$, it is different from $P(S_1S_3|Q_1Q_3)$ obtained by measuring $Q_1$ at time $t_1$ and $Q_3$ at time $t_3$ with outcomes $S_1$ and $S_3$, respectively.
Indeed, in the former protocol, the measurement $Q_2$ is performed and its outcome is discarded when forming the marginal; in the latter, $Q_2$ is not performed at all. Since an intermediate measurement can disturb the subsequent statistics, these two distributions are not generally equal.

The situation is different when summing or marginalising over later outcomes.
We expect that future measurement choices cannot affect earlier outcome statistics \cite{Mal_2016,Halliwell_2017}.
This is usually referred to as the principle of induction ($\IND$) and we assume it to be satisfied throughout the paper.
For example, the $\IND$ condition implies that summing $P(S_1S_2|Q_1Q_2)$ over $S_2$ yields $P(S_1|Q_1)$.

\subsection{Leggett–Garg inequalities and NSIT}
\label{sec:leggett_garg_inequalities}

In $1985$, Leggett and Garg proposed a test to distinguish quantum and classical behaviour in a system \cite{LG_1985}.
They introduced the notion of macrorealism and derived a set of inequalities involving the correlations between measurements performed at successive times \cite{LG_1985}.
Their standard derivation of the LGI assumes three conditions. Macrorealism per se ($ \MR_{\text{ps}}$) means that the measured quantity has a definite value at each time, independently of whether it is measured. Non-invasive measurability ($\NIM$) means that performing a measurement does not alter the subsequent statistics of the system. The third assumption is induction $\IND$, defined above \cite{LG_1985,Halliwell_2017}.

The violation of the original LGI gives a sufficient, but not necessary, to rule out macrorealism, since macrorealism can fail while all the LGIs are satisfied \cite{Kofler_2013,Clemente_2016,Halliwell_2017}.

The common LGI obtained in the three-measurement scheme, for $t_1<t_2<t_3$, is \cite{Emary_2014}
\begin{equation}\label{eq:LGI_123}
    \LGIonetwothree:\quad C_{12} + C_{23} - C_{13} \leq 1,
\end{equation}
where $C_{ij}:=\sum_{S_i,S_j}S_i S_j P(S_i S_j|Q_iQ_j)$ is the two-time outcome correlation in the experiment measuring at $t_i,t_j$ \cite{Mal_2016}.

Assuming induction, a violation of \eqref{eq:LGI_123} implies that at least one of the two assumptions, $ \MR_{\text{ps}}$ or $\NIM$, is not satisfied and, therefore, the system has quantum features intended as in the original Leggett and Garg paper \cite{LG_1985}.

The original LG scheme proves challenging to implement, especially when it comes to satisfying the $\NIM$ condition. Indeed, it is difficult to rule out measurement-induced disturbances under all experimental conditions. For this reason, over the years, different ways to test the violation of macrorealism and the presence of quantum features were proposed.

Particularly interesting are those based on the Quantum Non-Demolition Measurement (QNDM) approach \cite{solinas2013work,solinas2015fulldistribution,solinas2016probing,solinas2021,solinas2022,solinas2024,solinasPRA2017,Solinas2026, gherardini2026arxiv} and on the $\NSIT$ conditions \cite{Kofler2008,Kofler_2013,Halliwell2016}.
Even if different in concept and implementation, both approaches lead to stronger contraints on the system state and evolution since they give a necessary and sufficient condition to identify the presence of quantum features.
In the following, we focus on the $\NSIT$ approach and its application for random number generation.
For an alternative approach based on QNDM, the reader can refer to Ref.~\cite{solinas2026arxiv}.

For $t_i<t_j$, the two-time NSIT condition compares two experiments. In the first, both $Q_i$ and $Q_j$ are performed, and the outcome of the earlier measurement $Q_i$ is disregarded by summing over $S_i$. In the second, only $Q_j$ is performed, i.e., we measure only at time $t_j$.
The condition for the $\NSIT_{(i)j}$ to hold is that the distributions obtained in the two experiments satisfy 
\begin{equation}\label{eq:NSIT_2T}
 \NSIT_{(i)j}:\quad
 \sum_{S_i\in\{-1,+1\}}P(S_i S_j|Q_iQ_j)=P(S_j|Q_j).
\end{equation}
The two-time NSIT condition requires this relation to hold for every outcome $S_j\in\{-1,+1\}$ and every pair of measurement settings $Q_i,Q_j$. The notation $(i)j$ indicates that the earlier measurement $Q_i$ is present in the first protocol but omitted in the second, while $Q_j$ is performed in both protocols \cite{Kofler2008,Kofler_2013,Halliwell2016}.

\subsection{Intermediate and Strong Macrorealism}
\label{sec:intermediate_mr}

The possibility of certifying the randomness of a string of bits is related to the violation of a macrorealism condition.
Therefore, it is worth recalling two definitions of macrorealism used in the literature (for a more detailed discussion see Ref.~\cite{Halliwell_2019}).
These are called intermediate macrorealism $\MR_{\text{int}}$ and strong macrorealism $\MR_{\text{strong}}$~\cite{Halliwell_2019} and are ultimately related to the different experimental protocols used to measure the quantum system.

Intermediate macrorealism $\MR_{\text{int}}$ combines the three pairwise NSIT conditions defined in \eqref{eq:NSIT_2T} with the three-time LGI, and it is satisfied, i.e., the system has classical properties, if all these conditions are satisfied:
\begin{equation}\label{eq:MR_int}
\begin{aligned}
 \MR_{\text{int}}\equiv {}&\NSIT_{(1)2}\land \NSIT_{(1)3}\land \NSIT_{(2)3}\\
 &{}\land\LGIonetwothree\land\IND.
\end{aligned}
\end{equation}
Here, $\land$ denotes logical conjunction, so all the conditions in \eqref{eq:MR_int} must hold simultaneously. The condition $\LGIonetwothree$ is satisfied when $C_{12}+C_{23}-C_{13}\leq 1$ and violated otherwise. The symbol $\IND$ denotes the principle of induction introduced above.

By using only $\NSIT$ conditions, one arrives at an alternative definition of macrorealism, often called strong macrorealism $\MR_{\text{strong}}$ \cite{Clemente_2015,Halliwell_2017}.
The three-time NSIT conditions entering strong macrorealism are
\begin{align}
    \NSIT_{(1)23}:\quad
    \sum_{S_1}P(S_1S_2S_3|Q_1Q_2Q_3) &= P(S_2S_3|Q_2Q_3), \label{eq:NSIT_123_1}\\
    \NSIT_{1(2)3}:\quad
    \sum_{S_2}P(S_1S_2S_3|Q_1Q_2Q_3) &= P(S_1S_3|Q_1Q_3). \label{eq:NSIT_123_2}
\end{align}
and $\NSIT_{(2)3}$ as defined in \eqref{eq:NSIT_2T}.

Strong macrorealism requires consistency between the full three-measurement protocol and the protocols in which earlier or intermediate measurements are omitted \cite{Clemente_2015,Halliwell_2017}:
\begin{equation}\label{eq:MR_strong}
    \MR_{\text{strong}} \equiv \NSIT_{(2)3} \land \NSIT_{(1)23} \land \NSIT_{1(2)3} \land \IND.
\end{equation}

From a mathematical point of view, the NSIT conditions can be seen as constraints imposed on an underlying three-measurement probability distribution $P(S_1S_2S_3|Q_1Q_2Q_3)$. The failure of one of them implies that the data cannot be related to such a distribution and, therefore, that such underlying distribution does not exist. On the contrary, the verification of  $\MR_{\text{strong}}$ in \eqref{eq:MR_strong}, i.e., the simultaneous satisfaction of all the present $\NSIT$ conditions, implies that the data {\it can} be interpreted as extracted from such a classical distribution.

Both $\MR_{\text{int}}$ and $\MR_{\text{strong}}$ are necessary and sufficient conditions for a macrorealistic description of the statistics of their respective experimental protocols \cite{Halliwell_2017,Halliwell_2019}. 

\section{Predictability at two and three times}
\label{sec:predictability}

\subsection{Two-time predictability and the LGI}
\label{sec:two_time_bounds}

The idea that an outcome of a process is unpredictable is mathematically conveyed through the definition of {\it predictability} introduced by Mal \textit{et al.}~\cite{Mal_2016}.
We briefly recall the main properties of the two-time predictability and its relation with the LGI~\cite{Mal_2016}.

The relation between signal locality and unpredictability in Bell-type scenarios was first discussed by Cavalcanti and Wiseman~\cite{Cavalcanti_Wiseman_2012}.
Later, Mal \textit{et al.}~\cite{Mal_2016} used this idea to relate two-time predictability to sequential measurements and the LGI. In the temporal scenario considered here, we use the following condition of {\it perfect} predictability.

\begin{Definition}[Two-Time Predictability]\label{def:Pred_2}
A sequential measurement framework satisfies two-time predictability ($\Pred_2$) if, for every pair of measurement settings, the joint probability of each pair of outcomes is either zero or one:
\begin{equation}
    \begin{aligned}
        \Pred_{2}:\quad& P(S_1S_2|Q_1Q_2) \in \{0,1\},\\
        &\text{for all } S_1,S_2\in\{-1,+1\}\\
        &\text{and all measurement settings } Q_1,Q_2.
    \end{aligned}
    \label{eq:Pred_2_def}
\end{equation}
\end{Definition}
Because the joint probabilities are normalized, this means that, for each pair of settings, exactly one outcome pair occurs with probability one.

As shown in Refs.~\cite{Mal_2016,Nath_2024},  there is a strong relation between the $\mathrm{Pred}_{2}$ condition and the conjunction of $\NSIT_{(1)2}$,  $\NSIT_{(1)3}$ and $\NSIT_{(2)3}$, which we denote by $\NSIT_{2\text{T}}$, i.e., 
$\NSIT_{2\text{T}} = \NSIT_{(1)2} \land \NSIT_{(1)3} \land \NSIT_{(2)3} $.
That is, under the induction assumption,
\begin{equation*}
    \NSIT_{2\text{T}} \wedge \Pred_2
    \implies
    P(S_1S_2|Q_1Q_2)
    =
    P(S_1|Q_1)P(S_2|Q_2).
\end{equation*}
This can be related to the Leggett--Garg inequality to obtain 
\begin{equation} \label{eq:Pred2}
    \NSIT_{2\text{T}} \wedge \neg\LGIonetwothree
    \implies
    \neg\Pred_2,
\end{equation}
where $\neg$ denotes logical negation.

This gives a practical tool to certify the quantumness of the process and the corresponding generated random numbers: if the $\NSIT_{2\text{T}}$ conditions are satisfied, one checks $\LGIonetwothree$ and, when it is violated, the system has quantum properties and the outcome of the measurement cannot be predicted in terms of $\Pred_2$ in \eqref{eq:Pred_2_def}.

The comparison of \eqref{eq:MR_int} and the left-hand side of the implication \eqref{eq:Pred2} highlights the relation between the intermediate macrorealism condition $\MR_{\text{int}}$ and $\Pred_2$. Assuming the satisfaction of the $\NSIT_{2\text{T}}$ conditions, the violation of $\LGIonetwothree$ implies the violation of both $\MR_{\text{int}}$ and $\Pred_2$.

However, for future discussion, it is important to stress that within \eqref{eq:Pred2}, certifying the unpredictability of a process relies on a violation of the LGI.
As discussed above, the LGI gives only a sufficient condition. So, there can be some quantum processes that lead to unpredictable outcomes but we are unable to certify them because the LGI is satisfied.
In practical terms, this means that the ability to certify the quantumness and unpredictability is limited by the set of parameters that determine the dynamics and the measurements (see Sec.~\ref{sec:comparative_macrorealism} below for a detailed and quantitative discussion).

We also emphasise that the conditions $\Pred_2$ and $\NSIT_{2\text{T}}$ have distinct operational meanings. 
The condition $\Pred_2$ constrains the joint probabilities obtained in a fixed protocol in which both measurements are performed. By contrast, $\NSIT_{2\text{T}}$ imposes consistency between the statistics obtained in different measurement protocols, including protocols in which one of the measurements is omitted.
No claim about the logical independence of these two conditions is needed in the following. The argument only uses their conjunction as a set of sufficient hypotheses.

In particular, the fact that an outcome pair has probability one in a protocol where both measurements are performed does not imply that the same statistics are obtained when one of the measurements is omitted. This comparison is precisely what is tested by the corresponding NSIT conditions.


\subsection{Three-time predictability and its relation to $\Pred_2$}
\label{sec:three_time_defs}

Following the two-time definition in \eqref{eq:Pred_2_def}, we define three-time predictability as follows.
\begin{Definition}[Three-Time Predictability]\label{def:Pred_3}
A sequential measurement framework satisfies three-time predictability ($\Pred_3$) if, for every choice of measurement settings, the joint probability of each complete sequence of three outcomes is either zero or one:

\begin{equation}\label{eq:Pred_3_def}
\begin{aligned}
    \Pred_3:\quad& P(S_1S_2S_3|Q_1Q_2Q_3) \in \{0,1\},\\
    &\text{for all } S_1,S_2,S_3\in\{-1,+1\}\\
    &\text{and all measurement settings } Q_1,Q_2,Q_3.
\end{aligned}
\end{equation}
\end{Definition}


We first establish the relation between three-time and two-time predictability, under the induction assumption stated in Sec.~\ref{sec:useful_concepts}.

\begin{proposition}\label{prop:two_time_predictability}
In a sequential measurement framework satisfying induction, three-time predictability ($\Pred_3$) implies two-time predictability ($\Pred_2$):
\begin{equation*}
    \Pred_3 \implies \Pred_2.
\end{equation*}
\end{proposition}
    
\begin{proof}
Choose arbitrary outcomes $S_1,S_2\in\{-1,+1\}$ and arbitrary measurement settings $Q_1,Q_2$. Let $Q_3$ be any measurement setting at the later time $t_3$. By the induction assumption, performing the measurement at $t_3$ does not change the joint statistics of the earlier outcomes. Therefore,
\begin{equation}
    P(S_1S_2|Q_1Q_2)
    =
    \sum_{S_3} 
    P(S_1S_2S_3|Q_1Q_2Q_3).
\label{eq:marginalization_proof}
\end{equation}
By $\Pred_3$, every term in the sum on the right-hand side belongs to $\{0,1\}$, that is, $P(S_1S_2S_3|Q_1Q_2Q_3)\in\{0,1\}$ for all $S_3\in\{-1,+1\}$.
Since $P(S_1S_2|Q_1Q_2)$ is a probability, it satisfies
\[
0\leq P(S_1S_2|Q_1Q_2)\leq 1.
\]
Consequently, at most one term in the sum in \eqref{eq:marginalization_proof} is equal to one, and all the others vanish. Note that, for fixed $S_1,S_2$, the sum runs only over $S_3$ and gives the probability of one specific pair $(S_1,S_2)$, which can be zero; only the sum over all four pairs is equal to one. The sum is therefore either zero or one:
\begin{equation}
    P(S_1S_2|Q_1Q_2)\in\{0,1\}.
    \label{eq:Pred2_result}
\end{equation}
This is exactly the $\Pred_2$ condition introduced in \eqref{eq:Pred_2_def} for specific  $S_1,S_2,Q_1,Q_2$.
Since $S_1,S_2,Q_1,Q_2$ were chosen arbitrarily, \eqref{eq:Pred2_result} proves $\Pred_2$.
\end{proof}


\subsection{Connection between $\Pred_3$ and NSIT}
\label{sec:lemma_extension}

The following lemma connects the predictability condition $\Pred_3$ to the NSIT conditions discussed above.
The proof follows and extends the one presented in Ref. \cite{Mal_2016}.
\\
\begin{Lemma}
\label{lemma:three_time_extension}
In a three-time sequential measurement scenario, if $\Pred_3$, $\NSIT_{(1)3}$, $\NSIT_{(2)3}$, and $\NSIT_{(1)23}$ hold, then $\NSIT_{1(2)3}$ also holds:
\begin{equation*}
     \Pred_3 \land \NSIT_{(1)3} \land \NSIT_{(2)3} \land \NSIT_{(1)23}
     \implies \NSIT_{1(2)3}.
\end{equation*}
\end{Lemma}

\begin{proof}

Let us consider the joint probability distribution of outcomes $S_1$ and $S_3$ conditioned on the complete measurement array $Q_1, Q_2, Q_3$: $P(S_1S_3|Q_1Q_2Q_3)$. 
Here, $P(S_3|S_1 Q_1Q_2Q_3)$ denotes the probability of obtaining outcome $S_3$ conditioned on the observed outcome $S_1$ when all three measurements are performed.
By applying the probability chain rule, we can write:
\begin{equation*}
    P(S_1S_3|Q_1Q_2Q_3) = P(S_3|S_1 Q_1 Q_2 Q_3) P(S_1|Q_1 Q_2 Q_3).
\end{equation*}
By the induction assumption, future measurement choices do not affect the statistics of earlier outcomes.
Therefore, the marginal probability of $S_1$ depends solely on its local setting $Q_1$, $P(S_1|Q_1 Q_2 Q_3) = P(S_1|Q_1)$, yielding
\begin{equation*}
    P(S_1S_3|Q_1Q_2Q_3) = P(S_3|S_1 Q_1 Q_2 Q_3) P(S_1|Q_1).
\end{equation*}
We now enforce the three-time predictability condition ($\Pred_3$). Under $\Pred_3$, the marginal $P(S_1|Q_1Q_2Q_3)=\sum_{S_2,S_3}P(S_1S_2S_3|Q_1Q_2Q_3)$ is either $0$ or $1$, by the same argument used in the proof of Proposition~\ref{prop:two_time_predictability}. If it is $0$, both sides of the equation above vanish. If it is $1$, the outcome $S_1$ occurs with certainty, and conditioning on an event of probability one does not change the probability of $S_3$.
This establishes the property $P(S_3|S_1 Q_1 Q_2 Q_3) = P(S_3| Q_1 Q_2 Q_3)$.
Substituting this back into the joint distribution expression gives:
\begin{equation*}
    P(S_1S_3|Q_1Q_2Q_3) = P(S_3|Q_1 Q_2 Q_3) P(S_1|Q_1).
\end{equation*}
To expand the right-hand side, we insert the completeness identity over the intermediate outcome $S_2$, namely $1 = \sum_{S_2} 
P(S_2|Q_1Q_2Q_3)$:

\begin{eqnarray}
P(S_1S_3|Q_1Q_2Q_3) &=&  P(S_3|Q_1 Q_2 Q_3) \nonumber  \\
&&\sum_{S_2} P(S_2|Q_1Q_2Q_3) P(S_1|Q_1) \nonumber \\
&=& P(S_1|Q_1) \nonumber \\
   && \sum_{S_2} \Bigl[ P(S_3|Q_1 Q_2 Q_3) P(S_2|Q_1Q_2Q_3) \Bigr]. \nonumber
\end{eqnarray}
Since $\Pred_3$ makes the outcome $S_3$ deterministic for fixed measurement settings, the terms in the sum satisfy
\begin{equation*}
    P(S_3|Q_1Q_2Q_3)P(S_2|Q_1Q_2Q_3)
    =P(S_2S_3|Q_1Q_2Q_3).
\end{equation*}
Therefore,
\begin{equation*}
    P(S_1S_3|Q_1Q_2Q_3) = P(S_1|Q_1) \sum_{S_2} P(S_2S_3|Q_1 Q_2 Q_3).
\end{equation*}

At this point, if $\NSIT_{(1)23}$ is satisfied, namely, $P(S_2S_3|Q_1 Q_2 Q_3) = P(S_2S_3|Q_2 Q_3)$, we obtain
\begin{equation*}
    P(S_1S_3|Q_1Q_2Q_3) = P(S_1|Q_1) \sum_{S_2} P(S_2S_3|Q_2 Q_3).
\end{equation*}
Marginalizing over $S_2$ gives:
\begin{eqnarray}
    P(S_1S_3|Q_1Q_2Q_3) &=& P(S_1|Q_1) \sum_{S_2} P(S_2S_3|Q_2 Q_3) \nonumber \\
    &=& P(S_1|Q_1) P(S_3|Q_2 Q_3). \nonumber
\end{eqnarray}
Next, we use the $\NSIT_{(2)3}$ condition, i.e., $P(S_3|Q_2 Q_3) = P(S_3|Q_3)$:
\begin{equation}    
    P(S_1S_3|Q_1Q_2Q_3) = P(S_1|Q_1) P(S_3|Q_3).
\label{eq:proof_final_factorization}
\end{equation}
It remains to evaluate the right-hand side of the definition of $\NSIT_{1(2)3}$, that is, the joint probability $P(S_1S_3|Q_1Q_3)$ obtained when only the measurements $Q_1$ at $t_1$ and $Q_3$ at $t_3$ are performed (Sec.~\ref{sec:useful_concepts}). Its two single-time marginals are
\begin{eqnarray}
    \sum_{S_3}P(S_1S_3|Q_1Q_3)&=&P(S_1|Q_1),\nonumber\\
    \sum_{S_1}P(S_1S_3|Q_1Q_3)&=&P(S_3|Q_3),\nonumber
\end{eqnarray}
where the first equality follows from induction and the second from $\NSIT_{(1)3}$.
Both marginals take only the values $0$ and $1$. Indeed, by induction and by $\NSIT_{(2)3}$ and $\NSIT_{(1)23}$, respectively,
\begin{eqnarray}
    P(S_1|Q_1)&=&\sum_{S_2,S_3}P(S_1S_2S_3|Q_1Q_2Q_3),\nonumber\\
    P(S_3|Q_3)&=&\sum_{S_2}P(S_2S_3|Q_2Q_3)\nonumber\\
    &=&\sum_{S_1,S_2}P(S_1S_2S_3|Q_1Q_2Q_3).\nonumber
\end{eqnarray}
By $\Pred_3$, each of these sums contains terms equal to $0$ or $1$ and, being a probability, it is at most one; hence it is $0$ or $1$, as in the proof of Proposition~\ref{prop:two_time_predictability}.
A joint distribution whose marginals take only the values $0$ and $1$ factorizes. If $P(S_1|Q_1)=0$, then $P(S_1S_3|Q_1Q_3)\le P(S_1|Q_1)=0$; if $P(S_1|Q_1)=1$, the opposite value of $S_1$ has zero probability and $P(S_1S_3|Q_1Q_3)=P(S_3|Q_3)$. In both cases
\begin{equation*}
    P(S_1S_3|Q_1Q_3)=P(S_1|Q_1)P(S_3|Q_3).
\end{equation*}
Combining this relation with \eqref{eq:proof_final_factorization}, we obtain:
\begin{equation*}
    P(S_1S_3|Q_1Q_2Q_3) = P(S_1S_3|Q_1Q_3),
\end{equation*}
which is precisely the definition of $\NSIT_{1(2)3}$. 
This proves Lemma~\ref{lemma:three_time_extension}.
\end{proof}


\subsection{An NSIT criterion for three-time unpredictability}
\label{sec:sufficiency_strong_macrorealism}

We are now in a position to derive a condition for the violation of $\Pred_3$ that can be used to certify the quantum randomness in an outcome sequence.
To simplify the discussion, we introduce the symbols $\mathcal{A} \equiv \NSIT_{(2)3}$,
$\mathcal{B} \equiv \NSIT_{(1)23}$, $\mathcal{C} \equiv \NSIT_{1(2)3}$, and $\mathcal{D} \equiv \NSIT_{(1)3}$.
With this notation,  Lemma~\ref{lemma:three_time_extension} can be written as
\begin{equation*}
     (\Pred_3 \land \mathcal{D} \land \mathcal{A} \land \mathcal{B}) \implies \mathcal{C},
\end{equation*}
and the definition of $\MR_{\text{strong}}$ in \eqref{eq:MR_strong} \cite{Halliwell_2017,Halliwell_2019} reads 
\begin{equation*}
	\MR_{\text{strong}} \iff (\mathcal{A} \land \mathcal{B} \land \mathcal{C}).
\end{equation*}

Combining these two relations, $\Pred_3$ together with $\mathcal{D}$, $\mathcal{A}$, and $\mathcal{B}$ is sufficient for strong macrorealism:
 \begin{equation}
    \Pred_3 \land \mathcal{D} \land \mathcal{A} \land \mathcal{B} \implies \MR_{\text{strong}}.
    \label{eq:strong_sufficiency}
\end{equation}

The specific contrapositive of \eqref{eq:strong_sufficiency}, obtained by keeping $\mathcal{D}$, $\mathcal{A}$, and $\mathcal{B}$ satisfied while violating $\mathcal{C}$, is:
\begin{equation}
     \mathcal{D} \wedge \mathcal{A} \wedge \mathcal{B} \wedge \neg \mathcal{C} \implies \neg \Pred_3.
\label{eq:three_time_contrapositive}
\end{equation}

Equation~\originaleqref{eq:three_time_contrapositive} is the first main result of the paper and it is the three-time counterpart of the two-time unpredictability result of Mal \textit{et al.}~\cite{Mal_2016}, recalled in Sec.~\ref{sec:two_time_bounds}. When $\mathcal{D}$, $\mathcal{A}$, and $\mathcal{B}$ hold, it connects the violation of $\mathcal{C}\equiv\NSIT_{1(2)3}$ to the failure of three-time predictability, and therefore provides a practical test of the presence of randomness in the string of three outcomes. 

Despite the similarities between \eqref{eq:Pred2} and \eqref{eq:three_time_contrapositive}, there is an important difference that affects their practical use.
As discussed in Sec.~\ref{sec:two_time_bounds}, the application of \eqref{eq:Pred2} is limited by the fact that there can be quantum processes in which the LGI is satisfied.
On the contrary, once $\mathcal{D}$, $\mathcal{A}$, and $\mathcal{B}$ are satisfied, \eqref{eq:three_time_contrapositive} certifies the violation of $\Pred_3$ whenever $\mathcal{C}$ is violated.
At the same time, under the same conditions, the violation of $\mathcal{C}$ implies the violation of $\MR_{\text{strong}}$, and, thus, certifies the presence of quantum effects.
Therefore, the parameter values at which we witness quantum behavior through a violation of strong macrorealism are exactly those at which our test certifies quantum randomness in the three-outcome sequence.
This leaves much more freedom in choosing the parameters that determine the dynamics and the measurements: in the model of Sec.~\ref{sec:results}, randomness is certified for every value of the evolution parameter except three isolated points (see Sec.~\ref{sec:comparative_macrorealism}).

\section{A Tight Bound on Three-Time Min-Entropy}

Equation~\originaleqref{eq:three_time_contrapositive} is a qualitative statement: when
$\mathcal{A}$, $\mathcal{B}$, and $\mathcal{D}$ hold, a violation of $\mathcal{C}\equiv\NSIT_{1(2)3}$
excludes $\Pred_3$, and therefore the outcomes of the three measurements cannot be predicted with certainty.
It does not quantify how much randomness is certified.

\subsection{Outcome min-entropy}
\label{sec:three_time_min_entropy}

To quantify the degree of randomness of a string of bits, we use the min-entropy \cite{Konig_2009}.
For fixed measurement settings, the min-entropy is the negative base-two logarithm of the maximum probability of guessing the complete outcome string \cite{Konig_2009}.
For two-time sequences, Nath \textit{et al.}~\cite{Nath_2024} proposed the definition
\begin{equation} \label{eq:MinEntropy_2}
    H_{\infty}^{(2)} = -\log_2 \left( \max_{S_i, S_j} P(S_i S_j|Q_iQ_j) \right).
\end{equation}
This quantity measures the uncertainty of the outcome pair in the specified two-measurement protocol, in bits per run. 
In a system with outcomes with two possible values, $H_{\infty}^{(2)}$ ranges from 0 (perfect predictability) to 2 (maximum uncertainty for four possible outcomes).

Analogously, for the complete sequence of three measurements, we define the \textit{three-time min-entropy}:
\begin{equation} \label{eq:MinEntropy_3}
    H_{\infty}^{(3)} = -\log_2 \left( \max_{S_1,S_2,S_3} P(S_1S_2S_3|Q_1Q_2Q_3) \right),
\end{equation}
where $P(S_1S_2S_3|Q_1Q_2Q_3)$ is the joint probability of the three outcomes in the specified protocol.
This quantity lies between $0$ and $3$ bits per sequence, with the upper bound reached by a uniform distribution over the eight possible strings.
These are min-entropies of outcome distributions for fixed settings.


\subsection{The tight bound from NSIT violation}
\label{sec:certified_bound}

For the two-time protocol, Nath \textit{et al.}~\cite{Nath_2024} answered this question by deriving a lower bound on the min-entropy $H_\infty^{(2)}$ in \eqref{eq:MinEntropy_2} as a function of the amount of LGI violation.

Here we derive the analogous bound for the three-time min-entropy $H_\infty^{(3)}$ in \eqref{eq:MinEntropy_3},
as a function of the amount of violation of $\mathcal{C}$.
\paragraph*{Assumptions.}
We use the same assumptions as Ref.~\cite{Nath_2024}:
\begin{enumerate}
  \item[(i)] The system is a qubit, prepared in an unknown state
  $\rho=\tfrac12(\mathbb I+\vec n\cdot\vec\sigma)$, $|\vec n|\le1$~\cite{Nielsen_Chuang_2010}, which is not correlated with
  any other system~\cite{Nath_2024}.
  \item[(ii)] The measurements at $t_1$ and $t_2$ are projective measurements of $\sigma_z$, with projectors
  $\Pi_S=(\mathbb I+S\sigma_z)/2$, $S=\pm1$~\cite{Nielsen_Chuang_2010}.
  \item[(iii)] The measurement at $t_3$ is a general two-outcome positive operator-valued measure
  (POVM)~\cite{Nielsen_Chuang_2010},
  $M_\pm=\tfrac12\bigl[(1\pm a)\mathbb I\pm\vec b\cdot\vec\sigma\bigr]$, with $|\vec b|+|a|\le1$~\cite{Nath_2024}.
  \item[(iv)] The evolutions between $t_1$ and $t_2$ and between $t_2$ and $t_3$ are unknown unitaries $U_1$ and
  $U_2$~\cite{Nielsen_Chuang_2010}.
  \item[(v)] Induction ($\IND$) holds~\cite{Mal_2016,Halliwell_2017}.
\end{enumerate}
Assumption (iii) allows for an imperfect final detector, while the measurements at $t_1$ and $t_2$ are taken to be ideal,
as in the experiment of Ref.~\cite{Nath_2024}. No assumption is made on the state or on the dynamics.

\paragraph*{Violation parameters.}
To quantify how much the condition $\mathcal{C}$ in \eqref{eq:NSIT_123_2}~\cite{Clemente_2015,Halliwell_2017} is violated,
we introduce the following parameter.
\begin{Definition}[Violation of $\NSIT_{1(2)3}$]\label{def:v}
The violation of $\mathcal{C}\equiv\NSIT_{1(2)3}$ is given by the parameter
\begin{equation}\label{eq:def_v}
  v:=\max_{S_1,S_3}\Bigl|\sum_{S_2}P(S_1S_2S_3|Q_1Q_2Q_3)-P(S_1S_3|Q_1Q_3)\Bigr|.
\end{equation}
\end{Definition}
The parameter $v$ is the largest change, over the four outcomes $(S_1,S_3)$, produced in the joint statistics of
$t_1$ and $t_3$ by inserting the measurement at $t_2$ and discarding its outcome.
The condition $\mathcal{C}$ holds if and only if $v=0$.
It can be proven (see Lemma~\ref{lem:nz} in Appendix~\ref{app:proof}) that, under the assumptions above and with $\mathcal{A}$, $\mathcal{B}$, $\mathcal{D}$ satisfied, $v$ lies in $[0,1/4]$.

For the comparison with the two-time protocol, we parametrize the value of the three-time LGI in
\eqref{eq:LGI_123}~\cite{LG_1985} as in Ref.~\cite{Nath_2024},
\begin{equation}\label{eq:def_alpha}
  C_{12}+C_{23}-C_{13}=1+\alpha .
\end{equation}
The LGI is violated for $\alpha>0$, and for a qubit $\alpha\le1/2$~\cite{Nath_2024}.

\paragraph*{Optimization problem.}
The min-entropy that is guaranteed by an observed violation $v$ is obtained by maximizing the probability of the most
likely string over all states, unitaries, and final POVMs compatible with the observed statistics:
\begin{equation} \label{eq:PMax}
\begin{aligned}
  P^*=\max_{S_1,S_2,S_3}\;& P(S_1S_2S_3|Q_1Q_2Q_3)\\
  \text{subject to}\;& \mathcal{A},\ \mathcal{B},\ \mathcal{D}\ \text{satisfied},\\
  & \mathcal{C}\ \text{violated by } v,
\end{aligned}
\end{equation}
where the maximum is also taken over the eight strings $S_1S_2S_3$.
The certified min-entropy is then $H_\infty^{(3)}\ge-\log_2P^*$~\cite{Konig_2009,Nath_2024}.
This problem is the three-time counterpart of the one solved in Ref.~\cite{Nath_2024}, where the two-time NSIT conditions
and the LGI value $1+\alpha$ play the role of $\mathcal{A}$, $\mathcal{B}$, $\mathcal{D}$ and $v$.

\begin{Theorem}\label{thm:bound}
Under assumptions (i)--(v), if $\mathcal{A}$, $\mathcal{B}$, and $\mathcal{D}$ are satisfied and $\mathcal{C}$ is violated
with $v\in(0,1/4]$, then
\begin{equation*}
  P^*\le\frac{\bigl(1+\sqrt{1-4v}\bigr)^2}{8},
\end{equation*}
and the number of certified random bits per sequence is
\begin{equation}\label{eq:F_bound}
  H_\infty^{(3)}\ge F(v):=3-2\log_2\bigl(1+\sqrt{1-4v}\bigr).
\end{equation}
The bound is tight.
\end{Theorem}

The proof is given in Appendix~\ref{app:proof}.

\begin{figure}[t]
  \centering
  \includegraphics[width=0.48\textwidth]{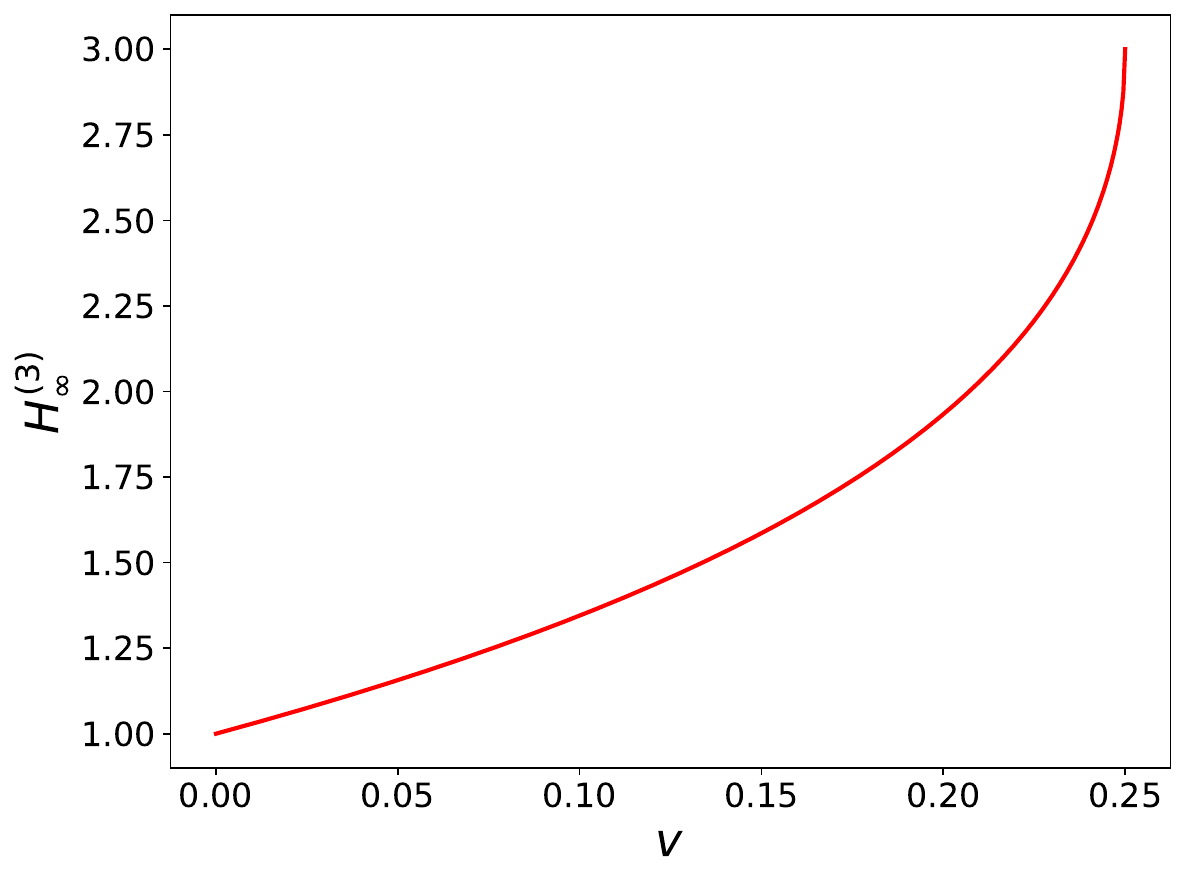}
  \caption{Lower bound $F(v)$ on the three-time min-entropy $H_\infty^{(3)}$, \eqref{eq:F_bound}, as a function of the
  violation $v$ of $\NSIT_{1(2)3}$ defined in \eqref{eq:def_v}.}
  \label{fig:F_bound}
\end{figure}

\begin{table}[t]
\caption{Comparison between the two-time protocol of Ref.~\cite{Nath_2024} and the three-time protocol of this work.
Both bounds are derived under assumptions (i)--(v).}
\label{tab:comparison}
\begin{ruledtabular}
\begin{tabular}{lcc}
 & Two times~\cite{Nath_2024} & Three times\\
\hline
Violated condition & $\LGIonetwothree$ & $\NSIT_{1(2)3}$\\
Parameter & $\alpha\in(0,1/2]$ & $v\in(0,1/4]$\\
$P^*$ & $\tfrac14\bigl(1+\alpha+\sqrt{1-2\alpha}\bigr)$ & $\tfrac18\bigl(1+\sqrt{1-4v}\bigr)^2$\\
Max.\ certified $H_\infty$ & $1.415$ of $2$ bits & $3$ of $3$ bits\\
\end{tabular}
\end{ruledtabular}
\end{table}

Figure~\ref{fig:F_bound} shows the bound $F(v)$. It increases monotonically from $1$ bit for $v\to0$ to $3$ bits at the
maximal violation $v=1/4$.
This point of maximal violation $v=1/4$ corresponds to the case in which all the three-outcome strings $S_1 S_2 S_3$ have probability $1/8$ and the outcome string reaches the maximum possible min-entropy.

For comparison, the bound of Ref.~\cite{Nath_2024} has the same
behavior as a function of $\alpha$, from $1$ bit for $\alpha\to0$ to $\log_2(8/3)\simeq1.415$ bits at $\alpha=1/2$,
but it remains well below the maximum achievable min-entropy, which is $2$ bits.

The two bounds are compared in Table~\ref{tab:comparison}.
As in Ref.~\cite{Nath_2024}, the bound assumes that the NSIT conditions $\mathcal{A}$, $\mathcal{B}$, and $\mathcal{D}$ hold
exactly. Since these conditions are equalities, an experimental implementation requires an analysis of their robustness
to small violations, analogous to the one in the Supplemental Material of Ref.~\cite{Nath_2024}.

\section{Single-Qubit Model and Protocol Comparison}
\label{sec:results}

We compare the operational conditions and outcome min-entropies of the two protocols $\Pred_2$ and $\Pred_3$.
The two-time randomness bound is taken from Nath \textit{et al.}~\cite{Nath_2024}, whereas the three-time bound is the one derived in Sec.~\ref{sec:certified_bound}. Both are evaluated on the qubit model described below.

To make the comparison more reliable, we choose the same evolution and parameters discussed in Ref. \cite{Nath_2024}. However, in comparing the results obtained we must keep in mind that the random strings are supposed to come from different experimental protocols; $\Pred_2$ is obtained from two sequential measurements while $\Pred_3$ requires three sequential measurements. As discussed in Sec. \ref{sec:three_time_min_entropy}, this affects the maximum min-entropy allowed.


\subsection{Model and outcome probabilities}

In the model, all three measurements are projective measurements of $\sigma_z$, i.e.,
$Q_1=Q_2=Q_3=\sigma_z$, with the projectors $\Pi_S$ of assumption~(ii).
Following Ref.~\cite{Nath_2024}, the qubit is prepared in the maximally mixed state
$\rho_0=\mathbb I/2$. Between two consecutive measurements,
separated by a time interval $\tau$, it evolves with
$U=\exp\left(-\frac{i}{2}\omega\tau\sigma_y\right)$ which does not commute with $\sigma_z$~\cite{Nielsen_Chuang_2010}.
The probability of a sequence of
three outcomes is given by $P(S_1S_2S_3|Q_1Q_2Q_3)=\operatorname{Tr}\bigl[\Pi_{S_3}U\Pi_{S_2}U\Pi_{S_1}\rho_0   \Pi_{S_1}U^\dagger\Pi_{S_2}U^\dagger\bigr]$
and reads
\cite{Nielsen_Chuang_2010} 
\begin{eqnarray}\label{eq:model_P123}
P(S_1S_2S_3|Q_1Q_2Q_3)
&=&\frac{1}{8} \left(1+S_1S_2\cos\omega\tau \right) \times \nonumber \\ 
&& \left(1+S_2S_3\cos\omega\tau\right).
\end{eqnarray}
The two-time probabilities are obtained in the same way, omitting the projector of the
measurement that is not performed:
\begin{equation*}
P(S_iS_j|Q_iQ_j)=\frac{1}{4} \left(1+S_iS_j\cos[(j-i)\,\omega\tau] \right),
\end{equation*}
where we used $U\rho_0U^\dagger=\rho_0$.

\subsection{Parameter ranges for certification: $\Pred_3$ versus $\Pred_2$}
\label{sec:comparative_macrorealism}

\begin{figure}[t]
  \centering
  \includegraphics[width=0.48\textwidth]{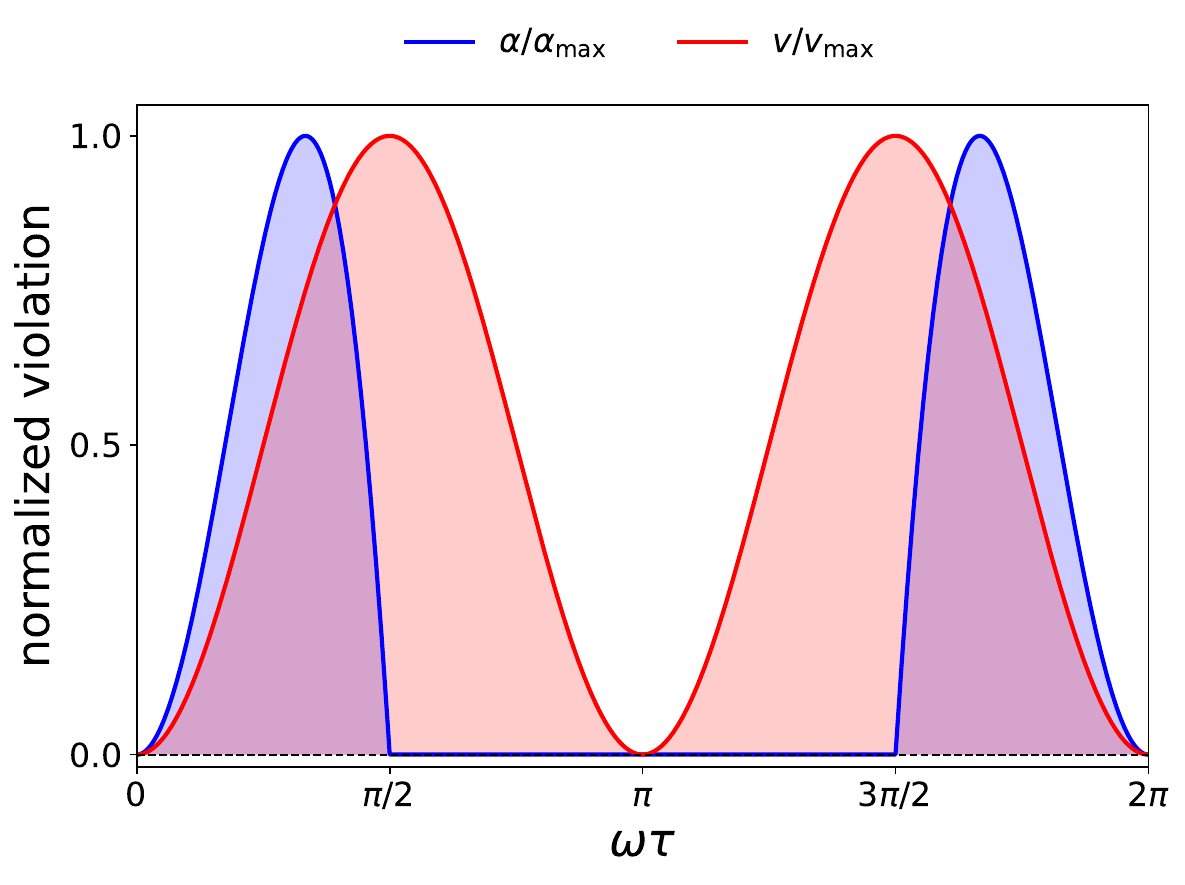}
  \caption{Violation parameters of the LGI, $\alpha$ (blue), and of $\NSIT_{1(2)3}$, $v$ (red), \eqref{eq:model_alpha_v},
  normalized to their maximum values $\alpha_{\max}=1/2$ and $v_{\max}=1/4$, as functions of $\omega\tau$. In the central
  region $\pi/2\le\omega\tau\le3\pi/2$ the LGI is satisfied and $\alpha$ is zero.}
  \label{fig:alpha_v}
\end{figure}

In Fig.~\ref{fig:alpha_v}, we show the regions in which it is possible to certify the quantumness of the process through $\Pred_2$ and through $\Pred_3$.
Since $\rho_0=\mathbb I/2$, the conditions $\mathcal{A}$, $\mathcal{B}$, and $\mathcal{D}$ hold for every $\omega\tau$
(see Appendix~\ref{app:proof}). From the two-time probabilities above, $C_{12}=C_{23}=\cos\omega\tau$ and $C_{13}=\cos2\omega\tau$, so that the LGI value is $C_{12}+C_{23}-C_{13}=2\cos\omega\tau-\cos2\omega\tau$.
The parameter $v$ that quantifies the violation of $\mathcal{C}$ can be calculated from \eqref{eq:def_v}.
The two violation parameters are
\begin{equation}\label{eq:model_alpha_v}
  \alpha=2\cos\omega\tau\,(1-\cos\omega\tau),\qquad v=\frac{\sin^2\omega\tau}{4}.
\end{equation}

As can be seen from Fig.~\ref{fig:alpha_v} the violation of the LGI occurs only for $\omega\tau\in(0,\pi/2)\cup(3\pi/2,2\pi)$. This is the only region in which we can certify the quantum randomness of $\Pred_2$.
By contrast, for $\omega\tau\in[\pi/2,3\pi/2]$, where the LGI is satisfied, we cannot certify the quantum origin of this randomness despite the fact that the underlying process is indeed quantum.

On the contrary, the parameter $v$ is different from zero for every $\omega\tau$ apart from the points $\omega\tau=0,\pi,2\pi$, which confirms that $\mathcal{C}$ is violated and hence, since $\mathcal{A}$, $\mathcal{B}$, and $\mathcal{D}$ hold, $\Pred_3$ is violated by \eqref{eq:three_time_contrapositive}.
As a consequence, we are able to certify the quantum origin of the randomness for every $\omega\tau\neq0,\pi,2\pi$.
This allows for more freedom in the choice of the dynamical parameter.

\subsection{Min-entropy and saturation of the bound}
\label{sec:comparison_min_entropies}

A second advantage of $\Pred_3$ over $\Pred_2$ concerns the amount of randomness generated per outcome string.
To quantify this advantage, we compare the two-time and three-time min-entropies, $H_\infty^{(2)}$ and $H_\infty^{(3)}$, defined in \eqref{eq:MinEntropy_2} and \eqref{eq:MinEntropy_3}, respectively.

\begin{figure}[t]
  \centering
  \includegraphics[width=0.48\textwidth]{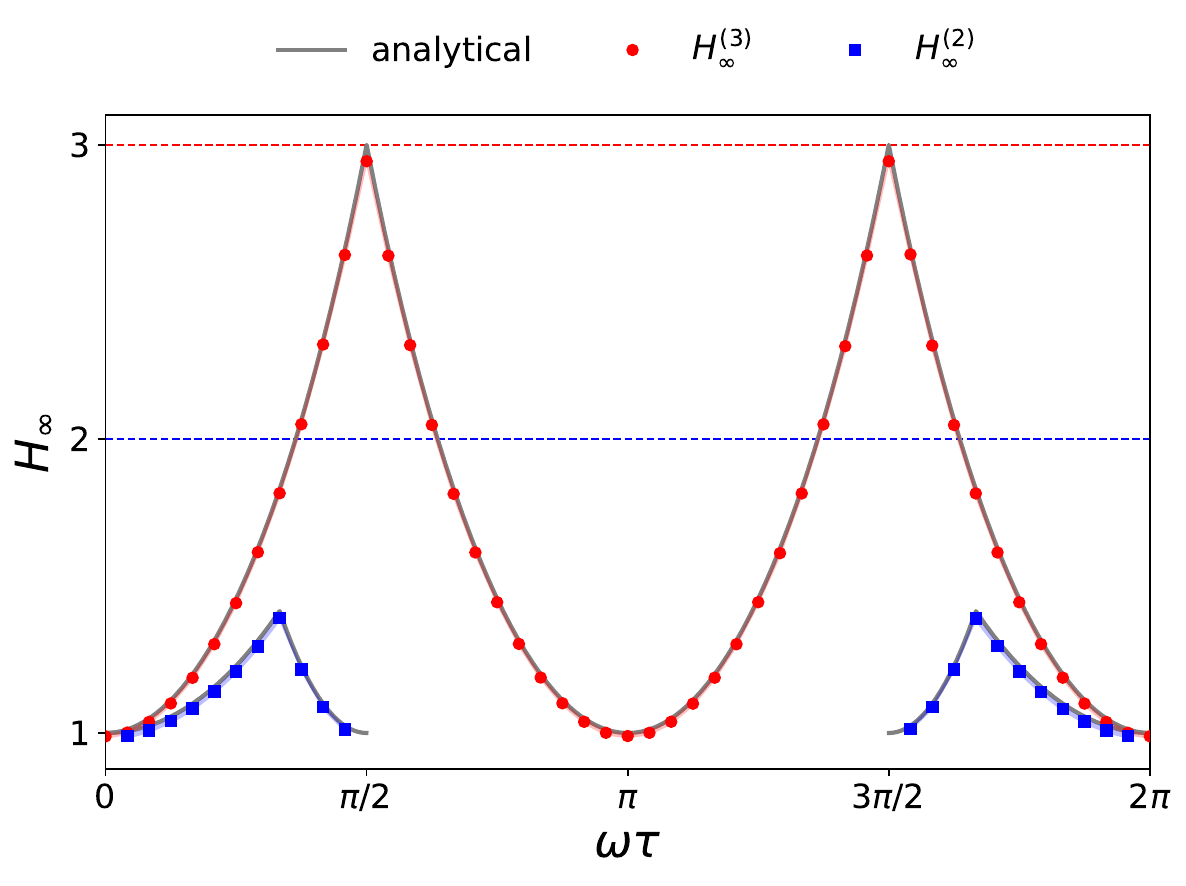}
  \caption{Min-entropies as functions of $\omega\tau$.
  Gray curves: analytical values of $H_\infty^{(3)}$ and $H_\infty^{(2)}$.
  The expression for $H_\infty^{(3)}$, given in \eqref{eq:model_H3}, coincides with the bound $F(v)$ in Theorem~\ref{thm:bound}.
  Red circles and blue squares: simulated values of $H_\infty^{(3)}$ and $H_\infty^{(2)}$, respectively, averaged over $R=200$ independent repetitions of $N=10^4$ runs each.
  Shaded bands indicate $\pm1$ standard deviation.
  $H_\infty^{(2)}$ is shown only in the LGI-violating region, $\alpha>0$, where Ref.~\cite{Nath_2024} certifies randomness.
  Dashed lines indicate the maximum possible min-entropies of $3$ and $2$ bits for three-time and two-time outcome strings, respectively (Sec.~\ref{sec:three_time_min_entropy}).}
  \label{fig:bounds_omegatau}
\end{figure}

For the chosen initial state and dynamics, the bound in Theorem~\ref{thm:bound} is saturated.
To show this, we maximize the joint probability in \eqref{eq:model_P123} over the outcomes $S_1$, $S_2$, and $S_3$ [see \eqref{eq:PMax}].
For fixed $S_2$, the products $S_1S_2$ and $S_2S_3$ can be chosen independently.
When $\cos\omega\tau\ne0$, both factors in \eqref{eq:model_P123} are therefore maximized by choosing outcomes such that $S_1S_2=S_2S_3=\operatorname{sgn}(\cos\omega\tau)$.
When $\cos\omega\tau=0$, all eight outcome strings have probability $1/8$.
Thus, in both cases,
\begin{equation*}
P^*
=\max_{S_1,S_2,S_3}P(S_1S_2S_3\mid Q_1Q_2Q_3)
=\frac{\left(1+|\cos\omega\tau|\right)^2}{8}.
\end{equation*}

From \eqref{eq:model_alpha_v}, we have
$\sqrt{1-4v}=|\cos\omega\tau|$, which gives $P^*=\left(1+\sqrt{1-4v}\right)^2/8$ and the boundary in Theorem  \ref{thm:bound} is saturated. Taking the negative base-2 logarithm, we obtain
\begin{equation}\label{eq:model_H3}
H_\infty^{(3)}
=F(v)
=1-2\log_2\left(\frac{1+|\cos\omega\tau|}{2}\right),
\end{equation}
with $v$ given in \eqref{eq:model_alpha_v}.
Hence, the three-time min-entropy coincides with the bound in Theorem~\ref{thm:bound} (see also Appendix~\ref{app:saturation}).
At $\omega\tau=\pi/2$ and $3\pi/2$, we have $v=1/4$ and $H_\infty^{(3)}=3$ bits, the maximum possible min-entropy for a three-bit outcome string.

By comparison, the two-time min-entropy is
\begin{equation*}
H_\infty^{(2)}
=1-\log_2\left[
\max\left\{
\cos^2\frac{\omega\tau}{2},\,
\sin^2\frac{\omega\tau}{2},\,
\cos^2\omega\tau,\,
\sin^2\omega\tau
\right\}
\right].
\end{equation*}
Within the LGI-violating region, this quantity attains its maximum,
$\log_2(8/3)\simeq1.415$ bits, at $\omega\tau=\pi/3$ and $5\pi/3$.
At these points, the LGI violation is maximal, $\alpha=1/2$, and the min-entropy coincides with the bound in Ref.~\cite{Nath_2024}.

Figure~\ref{fig:bounds_omegatau} compares the two min-entropies.
The three-measurement scheme certifies quantum effects whenever $v>0$ and, for suitable values of $\omega\tau$, attains the maximum possible min-entropy of $3$ bits.
By contrast, the two-measurement scheme certifies quantum effects only over a restricted range of $\omega\tau$ and reaches at most $\log_2(8/3)\simeq1.415$ bits, below the maximum possible value of $2$ bits.

To assess how accurately these values can be estimated from a finite number of runs, we simulated the measurement statistics of the model.
For each value of $\omega\tau$, we generated $N=10^4$ sequences of three projective measurements of $\sigma_z$ at times $t_1$, $t_2$, and $t_3$, sampling each outcome according to the Born rule and updating the state after each measurement according to the measurement postulate~\cite{Nielsen_Chuang_2010}.
For the two-time protocol, we generated $N=10^4$ outcome pairs for each of the three experiments $(Q_1,Q_2)$, $(Q_1,Q_3)$, and $(Q_2,Q_3)$, performing only the two measurements specified by each pair~\cite{Nath_2024}.
The min-entropies were estimated by substituting the observed relative frequencies for the probabilities in \eqref{eq:MinEntropy_2} and \eqref{eq:MinEntropy_3}.
To quantify the variability due to finite sampling, we repeated the entire procedure independently $R=200$ times.

Figure~\ref{fig:bounds_omegatau} shows the means over the $R$ repetitions, with shaded bands indicating $\pm1$ standard deviation across repetitions.
The standard deviations are below $0.03$ bits for $H_\infty^{(3)}$ and below $0.012$ bits for $H_\infty^{(2)}$, making the bands barely visible.
The simulated estimates closely follow the analytical curves, with a small downward offset that is largest near the entropy maxima.
This is a finite-sample effect: near these maxima, several outcome strings share, or nearly share, the maximum probability, and selecting the largest observed frequency tends to shift the min-entropy estimate downward.
This effect diminishes as $N$ increases.
These simulations illustrate the behavior of the relative-frequency estimator.
Certifying randomness from finite data would additionally require an appropriate upper confidence bound on the maximum outcome probability; developing such a certification procedure is beyond the scope of this work.


\section{Conclusion}
\label{sec:conclusion}

We have extended the operational analysis of predictability from two-time to three-time measurement sequences.
We have shown that three-time predictability, $\Pred_3$, implies two-time predictability, $\Pred_2$~\cite{Mal_2016}, and clarified its relation to no-signaling-in-time conditions and strong macrorealism~\cite{Clemente_2015,Clemente_2016,Halliwell_2019}.
We have obtained a tight lower bound on the three-time min-entropy as a function of the violation $v$ of the no-signaling-in-time condition $\NSIT_{1(2)3}$.

To compare the $\Pred_3$ and $\Pred_2$ schemes, we considered the single-qubit model of Ref.~\cite{Nath_2024}.
For this model, the three-time bound on the min-entropy generation is attained for every value of the evolution parameter $\omega\tau$.
Within the interval $\omega\tau\in[0,2\pi]$, the three-time protocol certifies the quantum origin of the randomness at every point (except $\omega\tau=0,\pi,2\pi$).
By contrast, the two-time protocol certifies randomness only where the LGI is violated, namely, $\omega\tau\in(0,\pi/2)\cup(3\pi/2,2\pi)$.

The three-time protocol also achieves a higher min-entropy per outcome sequence.
For suitable values of $\omega\tau$, it reaches $3$ bits, the maximum possible min-entropy for a sequence of three binary outcomes.
By comparison, the two-time protocol reaches at most $\log_2(8/3)\simeq1.415$ bits, approximately $71\%$ of its maximum possible value of $2$ bits.

These results highlight the advantages of the three-time scheme for generating certified quantum randomness.
Assessing its practical performance, however, requires understanding how noise affects both protocols.
Noise can affect the certification of violations of both $\NSIT_{1(2)3}$ and the LGI.
Because the two approaches rely on different measurement protocols and methods of data analysis, their relative robustness to noise cannot be inferred directly from the noiseless comparison.
We leave a systematic comparison of their robustness to future work.


\begin{acknowledgments}
{\it Acknowledgements---} 
D.M. and P.S. acknowledge financial support from INFN.
\end{acknowledgments}
%

\clearpage

\appendix
\section{Proof of Theorem~\ref{thm:bound}}
\label{app:proof}

\subsection{Parametrization}

As in Ref.~\cite{Nath_2024}, a unitary $V$ applied before the final measurement can be absorbed into $U_2$, so without loss
of generality the POVM in assumption (iii) can be taken diagonal,
\begin{equation*}
  M_\pm=\tfrac12\bigl[(1\pm a)\mathbb I\pm b\,\sigma_z\bigr],\qquad b\ge0,\quad |a|+b\le1 .
\end{equation*}
The projective case is $a=0$, $b=1$.

We work with Bloch vectors~\cite{Nielsen_Chuang_2010}. The state is $\rho=\tfrac12(\mathbb I+\vec n\cdot\vec\sigma)$, and a
unitary $U_k$ acts on Bloch vectors as a rotation $R_k\in SO(3)$~\cite{Nielsen_Chuang_2010}. A measurement of $\sigma_z$ whose
outcome is discarded maps $\vec r\mapsto r_z\hat z$, that is, it removes the transverse part
$\vec r_\perp:=(r_x,r_y,0)$~\cite{Nielsen_Chuang_2010}. We define
\begin{equation*}
\begin{gathered}
  \vec u:=R_1\hat z,\qquad \vec w:=R_2^{T}\hat z,\\
  c_1:=u_z,\qquad c_2:=w_z,\qquad s_k:=\sqrt{1-c_k^2}.
\end{gathered}
\end{equation*}
Both $\vec u$ and $\vec w$ are unit vectors.
For a Bloch vector $\vec r$ just before $U_2$, the probability of the outcome $S_3$ is
$P(S_3)=\tfrac12\bigl[1+S_3a+S_3b\,(R_2\vec r)_z\bigr]$, and $(R_2\vec r)_z=\vec w\cdot\vec r$.

\subsection{Probabilities and NSIT conditions}

In this appendix we use the shorthand $P_{123}(S_1S_2S_3):=P(S_1S_2S_3|Q_1Q_2Q_3)$, $P_{ij}(S_iS_j):=P(S_iS_j|Q_iQ_j)$,
and $P_j(S_j):=P(S_j|Q_j)$.

\begin{Lemma}\label{lem:prob}
Under assumptions (i)--(iv),
\begin{eqnarray}
  P_{123}(S_1S_2S_3)&=&\frac{1+S_1n_z}{2}\,\frac{1+S_1S_2c_1}{2}\nonumber\\
  &&\times\frac{1+S_3a+S_2S_3bc_2}{2},\label{eq:app_triple}\\
  \sum_{S_2}P_{123}-P_{13}&=&-\frac{1+S_1n_z}{2}\,S_1S_3\,\frac{b\,\vec w\cdot\vec u_\perp}{2},\label{eq:app_C}\\
  \sum_{S_1}P_{13}-P_3&=&-S_3\,\frac{b\,\vec w\cdot(R_1\vec n_\perp)}{2},\label{eq:app_D}\\
  \sum_{S_2}P_{23}-P_3&=&-S_3\,\frac{b\,\vec w\cdot(R_1\vec n)_\perp}{2},\label{eq:app_A}\\
  \sum_{S_1}P_{12}-P_2&=&-S_2\,\frac{(R_1\vec n_\perp)_z}{2}.\label{eq:app_12}
\end{eqnarray}
The left-hand sides of Eqs.~\originaleqref{eq:app_C}, \originaleqref{eq:app_D}, \originaleqref{eq:app_A}, and \originaleqref{eq:app_12} are the quantities
that vanish when $\mathcal{C}$, $\mathcal{D}$, $\mathcal{A}$, and $\NSIT_{(1)2}$ hold, respectively.
Moreover, $\mathcal{B}$ holds if and only if $\NSIT_{(1)2}$ holds, that is, if and only if $(R_1\vec n_\perp)_z=0$.
\end{Lemma}

\begin{proof}
\emph{\eqref{eq:app_triple}.} The measurement at $t_1$ gives $S_1$ with probability $(1+S_1n_z)/2$ and leaves the Bloch
vector $S_1\hat z$. After $U_1$ the vector is $S_1\vec u$, and the measurement at $t_2$ gives $S_2$ with probability
$(1+S_1S_2u_z)/2$, leaving $S_2\hat z$. After $U_2$, the final measurement gives $S_3$ with probability
$\tfrac12(1+S_3a+S_3bS_2c_2)$. Since each projective measurement removes all coherence~\cite{Nielsen_Chuang_2010}, the sequence of outcomes is a
Markov chain and its probability is the product of these factors.

\emph{Eqs.~\originaleqref{eq:app_C}--\originaleqref{eq:app_12}.} Each NSIT condition compares two protocols that differ only by a measurement
of $\sigma_z$ whose outcome is discarded, that is, by the removal of the transverse part of the Bloch vector at that time.
By linearity, the difference between the two probabilities is the contribution of this transverse part, propagated to the
next measurement.
For $\mathcal{C}$, the vector at $t_2$ is $S_1\vec u$, with weight $P(S_1|Q_1)$; its transverse part is $S_1\vec u_\perp$, and
its contribution to the probability of $S_3$ is $\tfrac12S_3b\,\vec w\cdot S_1\vec u_\perp$.
For $\mathcal{D}$, the part removed at $t_1$ is $\vec n_\perp$, propagated by $R_2R_1$.
For $\mathcal{A}$, the protocols have no measurement at $t_1$, and the part removed at $t_2$ is $(R_1\vec n)_\perp$.
For $\NSIT_{(1)2}$, the part removed at $t_1$ is $\vec n_\perp$, propagated by $R_1$ and read along $z$.

\emph{$\mathcal{B}\Leftrightarrow\NSIT_{(1)2}$.} In both protocols compared by $\mathcal{B}$ the measurement at $t_2$ removes
all coherence, so that $P(S_2S_3)=P(S_2)\,T(S_3|S_2)$ with the same transition probability $T$. Since
$\sum_{S_3}T(S_3|S_2)=1$, the equality for every $S_2,S_3$ is equivalent to the equality of the marginals of $S_2$, that is,
to $\NSIT_{(1)2}$.
\end{proof}

We checked Eqs.~\originaleqref{eq:app_triple}--\originaleqref{eq:app_12} against a direct density-matrix calculation for $2000$ random
choices of state, unitaries, and POVM; the largest deviation is of order $10^{-16}$.

\subsection{The NSIT conditions force a uniform first outcome}

\begin{Lemma}\label{lem:nz}
If $\mathcal{A}$, $\mathcal{B}$, and $\mathcal{D}$ hold and $\mathcal{C}$ is violated, then $n_z=0$, so that
$P(S_1|Q_1)=1/2$ for both outcomes. Moreover,
\begin{equation*}
  v=\frac{b\,|\vec w\cdot\vec u_\perp|}{4}\le\frac{b\,s_1s_2}{4}\le\frac14 .
\end{equation*}
\end{Lemma}

\begin{proof}
By $\mathcal{B}$ and Lemma~\ref{lem:prob}, $(R_1\vec n_\perp)_z=0$, so $R_1\vec n_\perp$ is already transverse.
Writing $\vec n=\vec n_\perp+n_z\hat z$ gives $(R_1\vec n)_\perp=R_1\vec n_\perp+n_z\vec u_\perp$.
Subtracting \eqref{eq:app_D} from \eqref{eq:app_A}, the conditions $\mathcal{A}$ and $\mathcal{D}$ give
\begin{equation*}
  b\,n_z\,(\vec w\cdot\vec u_\perp)=0 .
\end{equation*}
If $\mathcal{C}$ is violated, \eqref{eq:app_C} gives $b\,(\vec w\cdot\vec u_\perp)\neq0$, hence $n_z=0$.
With $n_z=0$, the four quantities in \eqref{eq:app_C} have the same modulus, and Definition~\ref{def:v} gives
$v=b|\vec w\cdot\vec u_\perp|/4$. Finally,
$|\vec w\cdot\vec u_\perp|=|\vec w_\perp\cdot\vec u_\perp|\le|\vec w_\perp||\vec u_\perp|=s_2s_1$, because $\vec u$ and $\vec w$
are unit vectors with $z$ components $c_1$ and $c_2$.
\end{proof}

This lemma is the analogue of Eq.~(34) of the Supplemental Material of Ref.~\cite{Nath_2024}, where the vanishing of the
two-time NSIT conditions forces $n_z=0$. In both cases the first outcome is uniform in every model compatible with the
constraints.

\subsection{Proof of the bound}

\begin{proof}[Proof of Theorem~\ref{thm:bound}]
By Lemma~\ref{lem:nz}, $P(S_1|Q_1)=1/2$. From \eqref{eq:app_triple} and $|a|\le1-b$,
\begin{equation*}
\begin{aligned}
  P^*&\le\frac12\,\frac{1+|c_1|}{2}\,\frac{1+|a|+b|c_2|}{2}\\
  &\le\frac12\,\frac{1+|c_1|}{2}\,\frac{2-b+b|c_2|}{2},
\end{aligned}
\end{equation*}
with the constraint $b\,s_1s_2\ge4v$ from Lemma~\ref{lem:nz}.

\emph{Step 1: the worst case is a projective final measurement, $b=1$.}
For fixed $c_1$, let $\kappa:=4v/s_1\le1$. The constraint becomes $b\,s_2\ge\kappa$. For fixed $b$, the factor
$2-b+b|c_2|$ increases with $|c_2|$, so the maximum is reached at the smallest allowed $s_2$, namely $s_2=\kappa/b$ and
$|c_2|=\sqrt{1-\kappa^2/b^2}$. This gives
\begin{equation*}
  h(b)=2-b+\sqrt{b^2-\kappa^2},\qquad h'(b)=-1+\frac{b}{\sqrt{b^2-\kappa^2}}>0,
\end{equation*}
so the maximum is at $b=1$, where $h=1+|c_2|$ with $s_1s_2=4v$. The same argument appears in Eq.~(56) of the
Supplemental Material of Ref.~\cite{Nath_2024}.

\emph{Step 2: maximization over $c_1$ and $c_2$.}
It remains to maximize $p:=(1+x)(1+y)$, with $x:=|c_1|$ and $y:=|c_2|$, under the constraint $(1-x^2)(1-y^2)\ge k^2$, where
$k:=4v$. Let $q:=(1-x)(1-y)$, so that the constraint reads $pq\ge k^2$. By the Cauchy--Schwarz inequality,
\begin{equation*}
  \sqrt p+\sqrt q\le\sqrt{(1+x)+(1-x)}\,\sqrt{(1+y)+(1-y)}=2 .
\end{equation*}
Setting $t:=\sqrt p$ and using $\sqrt q\ge k/t$, we obtain $t+k/t\le2$, that is, $t^2-2t+k\le0$, and therefore
$t\le1+\sqrt{1-k}$. Hence $p\le(1+\sqrt{1-4v})^2$ and
\begin{equation*}
  P^*\le\frac12\cdot\frac14\bigl(1+\sqrt{1-4v}\bigr)^2=\frac{\bigl(1+\sqrt{1-4v}\bigr)^2}{8}.
\end{equation*}
Equality holds for $x=y$, that is, $|c_1|=|c_2|=\sqrt{1-4v}$, with $b=1$, $a=0$, and $|\vec w\cdot\vec u_\perp|=s_1s_2$.
\end{proof}

\emph{Maximal violation.} Since $H_\infty^{(3)}\le3$ for any distribution over $2^3=8$ strings, at $v=1/4$ the theorem gives
exactly $H_\infty^{(3)}=3$. In this case Lemma~\ref{lem:nz} forces $b=1$ and $s_1=s_2=1$, that is, $c_1=c_2=0$, and therefore
$a=0$: all eight strings have probability $1/8$, and each measurement gives a uniform bit independent of the previous ones.

\subsection{Saturation by the model}
\label{app:saturation}

For $\rho_0=\mathbb I/2$ ($\vec n=0$), $U_1=U_2=\exp(-\tfrac i2\omega\tau\sigma_y)$, which is a rotation by $\theta=\omega\tau$
about $y$, and a projective final measurement ($a=0$, $b=1$),
\begin{equation*}
\begin{gathered}
  \vec u=(\sin\theta,0,\cos\theta),\qquad \vec w=(-\sin\theta,0,\cos\theta),\\
  \vec w\cdot\vec u_\perp=-\sin^2\theta ,
\end{gathered}
\end{equation*}
and $c_1=c_2=\cos\theta$. Since $\vec n=0$, Eqs.~\originaleqref{eq:app_D}, \originaleqref{eq:app_A}, and \originaleqref{eq:app_12} vanish for every
$\theta$, so $\mathcal{A}$, $\mathcal{B}$, and $\mathcal{D}$ always hold. The violation is $v=\sin^2\theta/4$ and
\begin{equation*}
  P^*=\frac12\Bigl(\frac{1+|\cos\theta|}{2}\Bigr)^2=\frac{\bigl(1+\sqrt{1-4v}\bigr)^2}{8},
\end{equation*}
which gives \eqref{eq:model_H3}. The model saturates the bound for every $\omega\tau$, as the strategy of Eq.~(60) of the
Supplemental Material of Ref.~\cite{Nath_2024} saturates the two-time bound.
A rotation about $x$ instead of $y$ gives the same statistics along $z$ and therefore the same result.

\end{document}